\documentclass[]{interact}

\usepackage{epstopdf}%
\usepackage[caption=false]{subfig}%

\usepackage[numbers,sort&compress]{natbib}%
\bibpunct[, ]{[}{]}{,}{n}{,}{,}%

\theoremstyle{plain}%

\theoremstyle{definition}

\usepackage[ruled,vlined]{algorithm2e}

\usepackage[english]{babel}
\usepackage{hyperref}
\usepackage{textcomp}
\usepackage[T1]{fontenc}
\usepackage[utf8]{inputenc}
\usepackage{dirtytalk}
\usepackage{gensymb}
\usepackage{tikz}
\usepackage{autobreak}
\usepackage{graphicx}

\theoremstyle{remark}

\begin{document}

\articletype{RESEARCH PROJECT}%

\title{Temperature-Mortality Association: Portuguese Extreme Weather Event Early Warning System}

\author{
\name{André Martins Brito\textsuperscript{a,b}\thanks{CONTACT André Brito. Email: \email{anm.brito@campus.fct.unl.pt}}}
\affil{\textsuperscript{a} School of Science and Technology, NOVA University Lisbon\\\textsuperscript{b} National Institute of Health Doctor Ricardo Jorge}
}

\maketitle

\begin{abstract}
Portugal is one of the European countries with the highest excess mortality during winter, even though winters are considered relatively mild. There is also an excess of mortality during the summer. This excess mortality is associated with a larger vulnerability of the Portuguese population to non-optimal temperature exposure caused by poor housing conditions, with deficient insulation and weak energy efficiency, and an ageing population. More frequent heat waves and cold spells due to climate change could result in excess deaths. %

An update of the heat and cold health early warning systems is proposed for use in Mainland Portugal. The aim was to develop a risk indicator, active throughout the whole year, and easily understood by the entire population, with the highest possible spatial resolution. Daily data of all-cause mortality and maximum, minimum and mean temperatures were gathered from public data sources for the 1995-2020 time period. District-specific temperature-mortality associations were estimated using different quasi-Poisson regressions. Linear threshold Distributed Lag Models (DLM) were proposed and estimated for cold and warm semesters, where minimum temperatures were considered in autumn/winter and maximum temperatures in spring/summer, to capture worst-case exposure scenarios. %
Influenza incidence was also included in the models to improve predictive performance. Model specification was selected per district independently based on goodness-of-fit criteria. 

Models proposed here could serve as updates for heat and cold health early warning systems, as they provide the results to maintain a risk indicator, active throughout the whole year, and easily understood by the entire population, with the highest possible spatial resolution for the data available for Mainland Portugal. Differences between the optimum district-specific models completely justify the need for region-specific warnings. Optimum cold thresholds were found to be relatively mild temperatures when compared to optimum heat thresholds, suggesting the effects of cold temperatures on mortality start at fairly mild temperatures. Evidence supporting the hypothesis that populations acclimatise to their own specific climates was found. %
\end{abstract}


\section{Introduction}

There is a clear association between temperature and human mortality, with both high and low ambient temperatures representing an increased risk to human health~\cite{GASPARRINI2015369}. Throughout the world, several studies attribute excess mortality to heatwaves, these being extended periods of heat exposure. Additionally, low ambient temperatures also play an important role in excess mortality. In general, cold has a bigger impact on mortality than heat~\cite{GASPARRINI2015369} and has also been shown to have an impact on morbidity~\cite{Song2017}. In addition, low or high temperatures may also have a lagged effect on mortality, increasing the number of recorded deaths only days after a possible exposure to unusual weather. On the other hand, sustained exposure to non-optimal temperatures over a certain period of time could also result in excess deaths~\cite{Gasparrini2013}. There needs to be an understanding of how mortality and morbidity are affected by temperature, in order to accurately warn the population of imminent danger to public health and implement preventive measures. Moreover, as global warming starts to have its effect on weather patterns, it is important to comprehend how increasingly likely extreme weather events impact mortality and morbidity and adjust measures to mitigate the effects of these events.

Extreme temperature events, included in Extreme Weather Events (EWE), are often referred to as heatwaves (for extreme heat) or as cold spells/waves (for extreme cold); however, there is no consensus definition for these events, with different criteria being used in different countries \cite{Laaidi2013,Yang2019}. 

In regard to heatwaves, the World Health Organization Regional Office for Europe (WHO/Europe) asserts that there is no standard definition for a heatwave. The EuroHEAT project carried out by {WHO/Europe} defined a heatwave as a period in which the maximum and minimum apparent temperatures are over the ninetieth percentile of the monthly temperature distribution for at least two days. Apparent temperature is a compound variable of temperature and humidity intended to measure an individual's relative discomfort in a given meteorological state~\cite{WHOEurope}. Similarly,~\citet{Yang2019} state that ``\emph{in general, heatwave is defined as several consecutive days [duration] with daily temperature measures exceeding specific threshold, including absolute threshold and relative threshold}''.

According to the Portuguese Institute for Sea and Atmosphere (IPMA), which adopts the definition provided by the World Meteorological Organization (WMO), a heatwave occurs when the maximum air temperature is 5°C higher than the average value of the daily maximum temperatures during a period of 6 consecutive days in the reference period (1961-1990)~\cite{IPMAHeatwave}.

On the other end of the temperature spectrum, according to the {WHO/Europe} harsh cold weather spells happen regularly across Europe. These severe meteorological conditions represent an aggravated health risk to the population, having grave impacts on mortality and morbidity, especially on vulnerable groups~\cite{WHOEuropeCold}. As it happens with heatwave definitions, at present, there is also no common description for a cold spell~\cite{Meng2022}. There is sufficient evidence that severe cold temperatures have an effect on mortality and morbidity and are a threat to individuals' health~\cite{Carmona2016,Antunes2017}. In accordance with the {WMO}, the {IPMA} considers that a cold wave occurs when the minimum air temperature is 5°C below the average value of the daily minimum temperatures during a period of 6 consecutive days in the reference period (1961-1990) \cite{IPMAColdwave}.

The effects of extreme cold and extreme heat on health have been studied extensively. However, extreme temperature events, i.e. heat or cold waves, are not those with the most attributable impact on mortality. In fact, days with moderate but non-optimum temperatures, i.e. days with moderate heat or cold, are attributed a larger number of deaths than days with extreme temperatures, with moderate cold surpassing moderate heat with regard to the mortality burden attributable to it \cite{GASPARRINI2015369}. Thus, the effects of the moderate temperature range on mortality should not be ignored as evidence shows. These results could also affect how public health protection measures are implemented.

Several studies focus on the effects of ambient temperature on mortality. However, these investigations consider ambient temperature as a proxy for individuals' exposure to temperature with temperature data being extracted, in most cases, from weather stations. The assumption that ambient temperature is a good proxy for individuals' exposure to temperature fails to recognise the fact that most of our time is spent indoors rather than outdoors. Indoor temperature is seldom considered in studies whose objective is to estimate the associations between mortality and temperature mostly due to the lack of indoor temperature measurements~\cite{Thai2019}. %

The definition of indoor temperature thresholds that ensure the health of occupants, given high or low outside temperatures, remains a challenge \cite{Anderson2013,Jevons2016}. Increasing temperatures caused by global warming, possibly even exacerbated by urban heat island effects, represent a threat to human health, as individuals may struggle to feel comfortable inside their own homes. Energy inefficient homes are harder to keep at an acceptable temperature for occupants and efforts to do so may prove to be far too expensive. An ageing population will further aggravate this issue due to their increased sensitivity to temperature.~\citet{Anderson2013} performed a literature review with the aim of summarising the groups vulnerable to heat exposure and identifying indoor heat thresholds for the United Kingdom. They identify a set of pre-existing health conditions that make sick individuals more vulnerable to heat exposure. These include obesity, the already mentioned cardiovascular and respiratory diseases, psychiatric and neurological disorders. In addition, older people, young children and people with impaired mobility, like those confined to bed, are also identified as vulnerable groups. Besides individual characteristics, the authors also summarise environment and building features that increase vulnerability to heat, such as living on the upper floor of a building, residing in urbanised areas, living in flat-roofed buildings and lack of ventilation or air conditioning at home. Given the number of variables that influence the vulnerability to heat exposure, indoor temperature thresholds are hard to define and fully justify. As such, the authors considered it unfeasible to suggest any maximum indoor temperature thresholds for national use given current knowledge of the effects of indoor temperature on health. The widely accepted indoor temperature range that minimises risk to health is the one defined by the WHO, between 18\textdegree C and 24\textdegree C. However, this range is not location, season or climate specific and is the default suggestion for worldwide application, without taking into account the adaptability and {thermoregulation} capabilities of individuals to local climates suggested by the evidence, as noted by \citet{Thai2019}. %

Evidence suggests that individuals are able to adapt to their local climate. The human {thermoregulation} and {acclimatisation} to ambient temperature abilities play a crucial role in how temperature affects health. Thus, optimal temperature range recommendations made by public health institutions should be sensitive to that \cite{Thai2019,Cheng2019}. In addition, behavioural adaptations, such as wearing light clothing in hot days or, on the other hand, turning on heating when it is cold, influence the temperature experienced and, thus, also affect health. However, these behavioural changes should be adjusted to ensure that outcomes are, in fact, beneficial to health and do not represent actions that would increase the risk of unfavourable outcomes. This is where the importance of public health policies and institutions and subsequent warning systems prevails. There needs to be an understanding of what behaviours should be applied to given situations and which should not, and recommendations need to be communicated to the population in order to encourage the correct responses. Effective communication and rational recommendations are extremely important, especially when it comes to extreme weather events, like heatwaves and cold spells, where simple behavioural adjustments can dictate whether an individual survives or not \cite{Vandentorren2006}. 

The European summer heatwave of 2003 is an important moment in history that provides crucial information about how extreme weather events can be devastating. It is estimated that this particular heatwave caused $30000$ excess deaths due to heat exposure all throughout Europe~\cite{Diaz2006}. Particularly in France, $15000$ excess deaths are attributed to this heatwave and the elderly were especially vulnerable. In an effort to understand what behaviours or health conditions increased the risk of mortality, a case-control study was performed by~\citet{Vandentorren2006} considering only people aged 65 or older who died during the 2003 heatwave in France. Results from this study showed that lack of mobility associated with poor state of health, cardiovascular, neurological and mental illnesses increased the risk of death. In respect to housing conditions, residing on the top floor of a building and deficient insulation were also risk increasing factors. Moreover, the bedroom's location and its exposure to sunlight were deemed to influence the risk of mortality. Bedrooms located right under the roof of buildings and a larger number of windows augmented the chances of death. In addition, individuals' behaviours directly impacted, positively and negatively, the risk of dying. For instance, people who attended air-conditioned or cooler venues, dressed lightly or used other tools at their disposal to remain cool were less likely to die. On the other hand, inadequate behaviours, like opening windows in the afternoon when outside temperatures were still high, were shown to increase the risk of mortality. The key takeaway from this study is that individuals who were able to adapt their behaviour accordingly were less vulnerable to heat. The authors suggest that recommendations from public health officials should encourage adequate behaviour changes like dressing lightly, attending cooler venues and opening windows in the hours of less heat, behaviours that clearly can make a difference when put into practice during extreme heat events.

An analysis performed by~\citet{Fowler2015} estimates the excess deaths attributable to cold temperatures through an Excess Winter Deaths Index (EWDI) during winter in several European countries. A pattern emerged in {EWDI} values per country, with countries in northern Europe having significantly lower {EWDI} values than southern European countries. Some of these southern countries are considered to have milder winters. Nevertheless, results show these countries have higher excess deaths in winter than those considered to have harsher winters. These findings suggest a higher vulnerability to lower temperatures of populations living in milder climates. Several factors may come into play when interpreting these results, for example, low income of individuals, which is directly correlated with national Gross Domestic Product (GDP), could impact their ability to remain warm due to the additional cost this represents. Moreover, building stock and adequate insulation could also play a role in individuals' exposure to cold temperatures. The authors also note that there is considerable heterogeneity in {EWDI} values between countries with identical climates, such as Mediterranean countries, and state that public health intervention can have a differentiating effect. With the objective of making sense of why some European countries suffer from excessively higher winter deaths than others, \citet{Healy2003} set out to determine whether other potential causative factors could explain this excess in mortality. Time series data from 14 European Countries were gathered containing information about all-cause mortality, macro- and socio-economic variables, health care and housing conditions, for the 1988-1997 time period. By calculating a coefficient of seasonal variation in mortality for the 14 countries, the obtained results show that Portugal had the highest seasonal variation in mortality within this set of European countries in the time period considered, with an increase of 28\% above the expected mortality rate, which translates to 8800 premature deaths during winter time per year. After Portugal, Ireland and Spain also present high seasonal variation in mortality. The macroeconomic state of a country was also shown to have an association with excess mortality during winter. Indeed, higher {GDP} per capita countries displayed lower mortality variation during winter, while countries with lower {GDP} per capita (e.g. Portugal and Spain) exhibit significantly higher mortality variations. Similarly, lower health care expenditure, high levels of income poverty and inequality and deficient building stock insulation are all associated with higher mortality variations. All of these factors combined could explain why Portugal shows the highest excess mortality during winter out of all the 14 countries throughout the study period. This research shows that non-climate related factors, such as macro- and socio-economic factors, have an impact on mortality. This means deaths can be prevented by more favourable economic conditions, enhanced public health services and improved building stock conditions.

As a result of these studies, the importance of public health institutions and actions is clear, as they can prevent the untimely death of several individuals by intervening accordingly to current circumstances. In Portugal, a Heat-Health Early Warning System - {ICARO} - has been in operation since 1999~\cite{Nogueira2008} and was developed by the National Institute of Health Doctor Ricardo Jorge (INSA). The underlying model to the {ICARO} System is built upon knowledge obtained by analysing the effects of previous heatwaves in Portugal. In 2003, during that year's summer heatwave, the underlying model of this system was able to successfully predict harmful effects on mortality considering only air temperature values \cite{Nogueira2008}. The 2003 heatwave episode proved to be an opportunity to improve the model given the new data obtained regarding the effects of extreme heat events. The Heat-Health Early Warning System is able to report the risk level related to heat for each of the 5 main health regions of mainland Portugal and is active between May and September. For the winter, another health warning system - {FRIESA} - was developed based on Poisson regression models and it is able to predict mortality associated with exposure to cold temperatures for only two districts of mainland Portugal, the Lisbon and Porto districts~\cite{Antunes2017}. 

Portugal has 308 municipalities within its 18 districts and two autonomous regions: 278 of them are on the mainland, 11 in the Autonomous Region of Madeira, and 19 in the Autonomous Region of Azores. Mainland Portugal is located between latitudes 37\textdegree N and 42\textdegree N, which is a transitional region between the sub-tropical anticyclone and the subpolar depression zones. Its climate is characterised by a mostly mild Mediterranean climate highly conditioned by the proximity to the Atlantic Ocean and its orography, also exhibiting substantial variability between years and powerful seasonality. Due to its geographic location, mainland Portugal is also prone to extreme weather events like heatwaves, droughts and even floods. Precipitation and air temperature also vary largely across the territory. In the north of Portugal annual precipitation is far more abundant than in the south, while average air temperature in the south varies substantially more than in the central and northern parts of the country. In a relatively small country, several climate variables vary along north to south and east to west directions~\cite{Miranda, DeLima2013}. These climate characteristics denote a high degree of variability in environmental exposure within the country and, therefore, are sufficient to justify the existence of temperature related warning systems with the highest spatial resolution possible, which \emph{tailor} the warning to each distinct area. 

Besides climate variables, a region's socio-economic, demographic and building stock characteristics should also be considered when designing a warning system as they have an influence on the temperatures experienced by individuals and their thermal comfort and may vary significantly between regions, especially in Portugal.

About 80\% of the Portuguese population resides in three out of seven regions, Norte, Área Metropolitana de Lisboa and Centro (NUTS II). The Alentejo region is consistently losing inhabitants and there is a clear trend of outflow of people from more inland areas to coastal ones which results in a concentration of older individuals in inland areas. There are also discrepancies of income per region, with Lisboa being where people earn, on average, the most and Norte where people earn, on average, the least~\cite{Census2011}. These demographic and socio-economic traits combined with climate variability contribute to a heterogeneous vulnerability of individuals to temperature exposure within the country. Residential building stock may influence the temperature experienced by individuals when indoors~\cite{Vandentorren2006} and, thus, has an impact on the risk of death, in spite of the lack of research on the relationship between indoor temperatures and mortality~\cite{Thai2019}. Indoor temperature is affected not only by outdoor temperature but also by construction material, proper insulation and energy efficiency of a building. An analysis performed by~\citet{Oliveira2017} attempted to provide an overview of the building stock in Portugal by considering energy certificates that can be associated with better indoor environments. Their results show a fairly heterogeneous characterisation of the building stock per region in Portugal. For instance, the authors found that the Lisbon Metropolitan Area is the area with the largest proportion of old buildings whereas the Algarve had the lowest proportion of old buildings. In regard to the energy certificates analysed, 30\% of buildings in the Alentejo and Centro regions had the lowest rating possible. The results presented showed that a notable proportion of buildings in Portugal do not guarantee a healthy environment for their occupants, which combined with low average income and an ageing population creates a worrying scenario for the Portuguese population where individuals may not be able to be comfortable inside their own homes. Hence, the argument for a temperature related warning system with a high spatial resolution is well established. 

\section{Objectives}
\label{sec:Objectives}

The general objective of this work is to contribute to the understanding of how temperature exposures (high and low) influence mortality and morbidity, considering the highest spatial resolution in Mainland Portugal through an analysis of all-cause mortality (death counts). Hopefully, this knowledge will help to adjust public health actions to current circumstances and to specific locations given the risk they were estimated to represent. 

INSA currently operates two different extreme temperature exposure early warning systems. One of these early warning systems, ICARO, operates during the summer months and it is based on a linear regression model, while the other early warning system, FRIESA, operates during the winter months and it is based on a quasi-Poisson regression model. Each early warning system provides daily risk indicators based on temperature forecasts which are then exchanged with civil protection agencies, public health officials, decision makers and other stakeholders. When it comes to the public health early warning systems currently operating in Portugal, two problems were identified. Firstly, heat and cold related warning systems are based on different analytical models and their results have different interpretations which could confuse those responsible for implementing appropriate prevention measures. Secondly, the warning systems have different coverage of the Portuguese territory, with the winter system only providing warnings for 2 out of the 18 districts in Mainland Portugal. As stated before, the climate, socio-economic, demographic and building stock variability between geographical areas in Portugal completely justifies the need for a nationwide coverage with augmented spatial resolution. Hence, an update of the temperature-related warning systems is needed. 

The main goal of this work is to develop an all-year-round indicator for the risk of mortality due to heat and cold related exposures for the whole country, with the highest spatial resolution possible, by resorting to state-of-the-art modelling techniques. This indicator is to be presented to and understood by the general public and is not aimed only at public health officials, which represents a challenge. The objective is to provide a nationwide overview of the temperature related risks with specific information available for each of the territory subsections and to simplify targeted action on communities with higher vulnerability by reaching a wider audience. 

The \textit{{RELIABLE}} Project provided a wide range of data, making use of new public data sources, pertaining to temperature and mortality, with several levels of disaggregation. From these data it was possible to extract information about the evolution and characteristics of mortality per municipality and district of Mainland Portugal, and the intensity and duration of extreme temperature events during the study period, something that has become ever more important as the effects of climate change increase and climate becomes ever more volatile.

\section{Data Sets}

\subsection{Data Presentation and Preprocessing}

For this work, information about mortality, morbidity, temperature, demographic and influenza incidence was available. Focus was given to the 1995 - 2020 time period.

All-cause mortality data for Portuguese residents was provided by Statistics Portugal (INE) for the 1995 - 2020 time period. In the data set provided by INE, with $2\,793\,537$ records, each row corresponds to an individual's death. About the individuals there is information about:

\begin{itemize}
  \item \texttt{ANO\_MORTE} - Year of death;
  \item \texttt{MES\_MORTE} - Month of death;   
  \item \texttt{DIA\_MORTE} - Day of death;
  \item \texttt{DT\_CC\_RESID} -  Municipality of residence;
  \item \texttt{SEXO} - Gender (1 - Male; 2 - Female; 3 - Unknown); 
  \item \texttt{IDADE\_ANO} - Age (years);
  \item \texttt{ANO\_NASCIM} - Year of birth;
  \item \texttt{LOCAL\_MORTE} - Place of death (1 - House; 2 - Medical facility; 3 - Other; 4 - Unknown);  
  \item \texttt{PAIS\_RESID} - Country of residence or birth country;
  \item \texttt{MES\_NASCIM} - Month of birth;
\end{itemize}

Variables \texttt{ANO\_MORTE}, \texttt{MES\_MORTE} and \texttt{DIA\_MORTE} were complete, with zero records for missing information. Concerning the \texttt{DT\_CC\_RESID} variable, there were $11\,034$ death records with invalid municipality codes. The records containing these invalid codes were aggregated together and set to resemble a non-existent municipality here coded as ``\texttt{INVALID}''. The \texttt{SEXO} (gender) variable has $5$ records with unknown gender. Furthermore, there were $276$ records with missing age. Unfortunately, the age cannot be computed through other variables (e.g. \texttt{ANO\_MORTE} - \texttt{ANO\_NASCIM}), because these are actually the records that have an invalid \texttt{ANO\_NASCIM} (year of birth) of $9999$. The records with missing age were deleted. \texttt{MES\_NASCIM} (month of birth) was incomplete, with $104\,215$ records with missing month of birth or with a nonexistent month. Month of birth is not a crucial piece of information, as the analysis performed here relies on the individual's age. \texttt{PAIS\_RESID} may refer to country of residence or country of birth, thus, this information was disregarded and more importance was given to the municipality of residence. Records pertaining to the municipalities included in the Autonomous Region of Madeira and Azores were also discarded, as this work only focuses on the municipalities of Mainland Portugal. The raw mortality data allow for flexible aggregations. Data can, thus, be aggregated to daily, weekly, monthly and/or yearly mortality counts by municipality, district and/or age group. 

After mortality data preprocessing, there were $2\,650\,111$ death records, in Mainland Portugal.

For each municipality, there are $9\,497$ records on temperature data. The data is complete and no outliers were detected. The Montijo municipality is physically divided in two and, thus, two temperature files were created for this municipality. To have only one temperature file for each of the municipalities, the Montijo files were combined in the following way: 
\begin{itemize}
    \item a minimum temperature variable was computed by selecting the lowest minimum temperature between the two files;
    \item a mean temperature variable was computed by calculating the mean between the mean temperature recordings in the two files;
    \item a maximum temperature variable was computed by selecting the highest maximum temperature between the two files.
\end{itemize}  
By doing this, any extreme temperature recordings, high or low, were preserved.

Concerning the demographic information, annual average resident population (numbers) by municipality of residence and age group were exported from the data bases of INE for the 1995 - 2020 time period. 

Weekly incidence of influenza-like illness (ILI) per $100\,000$ residents was provided by INSA for the 1995 - 2020 time period. No regional disaggregation was possible, hence, the incidence rate pertains to the whole country of Portugal. No other influenza indicator made available by the Transparency Portal of the Portuguese National Health Service \cite{PT_SNS} had the desired time span to include the whole study period.

\subsection{Data Aggregation and Preparation}\label{sec:Data.Agg}

As mentioned before, many of the investigations regarding temperature-mortality associations rely on daily data for mortality counts and climate variables for specific cities or regions. Thus, the several data sets provided for this work needed preparation to comply with such structure. 

Mortality and morbidity data were aggregated in order to obtain daily count time series for districts, municipalities and the whole Portuguese Mainland. Daily counts per age group could also be computed. For instance, deaths that occurred in the same district, in the same day and belonged to a specific age group were counted and a daily death count for that particular day, age group and district was obtained. However, some days had a zero death or hospitalisation count. For each district or municipality daily time series counts of deaths or hospitalisations per cause (all-, respiratory- and circulatory-causes) were computed. Besides the overall death and hospitalisation counts, age groups considered in this work were $[0,65)$ and $\geq 65$. The series start at 01/01/1995 and end at 31/12/2020, composed of $9\,497$ observations (days).

Moreover, following other investigations \cite{Barnett2010,Cheng2019}, the year was classified into two periods, a warm semester and a cold semester. The warm semester included the months of May, June, July, August, September and October while the cold semester included January, February, March, April, November and December. 

As mentioned before, temperature data relate to municipalities. If an analysis was to be performed at the district level, municipality temperature would not be representative of the whole district, as districts are composed of several municipalities. The temperature of only one municipality would not be representative of the temperature of an entire district. Hence, it was necessary to combine the temperature data from each municipality to have a temperature exposure for each district.
The rationale was to formulate a temperature index for the district. This index was computed using the weighted average of the temperatures recorded in each municipality of a district, with the resident population of each municipality as weights. The index $ i\_temp_t$ is formulated as follows
\begin{align}\label{cha3:eq:temp_dist}
\begin{split}
    i\_temp_t(D) = \frac{\sum_{M \in D} {pop}_t(M) \times temp_t(M) }{\sum_{M \in D} {pop}_t(M)} 
\end{split}
\end{align}
where $D$ refers to a specific district, $M$ refers to the municipality that belongs to district $D$ ($M\in D$), $i\_temp_t(D)$ refers to the temperature index in day $t$ for district $D$, $temp_t(M)$ refers to the temperature recorded in day $t$ in municipality $M$, $pop_t(M)$ refers to the estimated resident population in municipality $M$ in the year to which day $t$ belongs. The temperature index was calculated as described for minimum, mean and maximum temperatures, thus, $temp_t$ will refer to minimum, mean and maximum temperature in day $t$.

Furthermore, the influenza incidence data are a weekly rate estimated for the entire country. Thus, to be of use for this work, it was necessary to assume that this rate would be representative of the incidence of influenza in each district or municipality. A simple linear interpolation was used to transform weekly data into daily data.

The data preparation resulted in the construction of data sets for each municipality and district, each with $9\,497$ daily observations, for the time period between 01/01/1995 and 31/12/2020, composed by the following variables:

\begin{itemize}
  \item \texttt{District} or \texttt{Municipality} - District or municipality; 
  \item \texttt{deaths} - Number of deaths;
  \item \texttt{deaths\_[0,65)} - Number of deaths for the $[0,65)$ age group; 
  \item \texttt{deaths\_>=65} - Number of deaths for the $\geq 65$ age group; 
  \item \texttt{tmin} - Minimum temperature (\textdegree C) (index minimum temperature in the case of districts);
  \item \texttt{tmean} - Mean temperature (\textdegree C) (index mean temperature in the case of districts);
  \item \texttt{tmax} - Maximum temperature (\textdegree C) (index maximum temperature in the case of districts);
  \item \texttt{pop\_total} - Annual estimated resident population for the specific municipality or district;
  \item \texttt{pop\_[0,65)} - Annual estimated resident population aged between 0 and 64 for the specific municipality or district;
  \item \texttt{pop\_>=65} - Annual estimated resident population aged 65 or over for the specific municipality or district;
  \item \texttt{Semester} - Classification between \emph{warm} or \emph{cold} according to the month;
  \item \texttt{ILI} - Computed influenza-like illness incidence.  
\end{itemize}

All data manipulation and analysis was made using the \texttt{R} software \cite{R} in the RStudio environment \cite{Rstudio}.

\section{Methods}

\subsection{Generalised Linear Models}\label{sec:GLM}

A Generalised Linear Model (GLM) can be characterised by the following equation \cite{Modelos2020},
\begin{align}
   g\left(\mu_t\right) = g\left(E[Y_t|\boldsymbol{X}_t]\right) = \beta_0 + \beta_1 X_{1,t} + \beta_2 X_{2,t} + \dots + \beta_N X_{N,t}
\end{align}
where $Y_t,X_{1,t},X_{2,t},\dots,X_{N,t}$ are the random variables that constitute the model observed at time $t, ( t = 1, \dots, T )$, $Y_t$ denotes the response variable and $X_{1,t},X_{2,t},\dots,X_{N,t}$ represent the explanatory variables. $\beta_0,\beta_1,\beta_2, \dots, \beta_N$ are the model parameters and $E[Y_t|\boldsymbol{X}_t]$ is the expected value of $Y_t$ given the explanatory variables at time $t$. There is a linear relationship between the explanatory variables and the conditional expectation of the response variable $Y_t$ transformed by the so-called link function $g(\cdot)$. Hence, GLMs are regression models linear in the parameters.

GLMs rely on the assumption that the response variable's distribution belongs to the exponential family, also known as the Exponential Dispersion Model (EDM) family. Based on the notation presented in \citet{Dunn}, the distributions belonging to the {EDM} family of distributions have a probability density function $f_Y(y;\theta,\phi)$, if $Y$ is a continuous variable, or a probability mass function $f_Y(y;\theta,\phi)$, if $Y$ is a discrete variable, that can be represented in the following form
\begin{align}\label{eq:EDM}
\begin{split}
f_Y(y;\theta,\phi) = a(y,\phi)\exp\left\{ \frac{y\theta - \kappa(\theta)}{\phi} \right\}
\end{split}
\end{align}
where $\theta$ is the canonical parameter, $\kappa(\theta)$ is a function of $\theta$ called the cumulant function, $\phi$ is a dispersion parameter and $a(y,\phi)$ is a normalising function that ensures $f_Y(y;\theta,\phi)$ is, in fact, a probability function. Equation \ref{eq:EDM} represents the EDM distribution's probability function in the canonical form. Other forms of representation are possible.

With count data, frequently described as having a Poisson distribution, one may need to take into account the context in which the counts were observed. For instance, when dealing with mortality data pertaining to different locations and at different points in time, one needs to account for the number of individuals that may die in each location at a given time, meaning the exposed population \cite{Dunn,Barnett2010}. The population number varies between locations and points in time and, consequently, so does the expected number of deaths based on that exposed population. Hence, the inclusion of an offset in a Poisson regression converts our response variable from a count of events into a rate of events.

In this work, a particular focus will be given to the Poisson regression, as this will be the basis for the developed mortality-temperature models. Poisson regression estimates the expected value of the response variable (event counts), in this study, death counts based on exposure to extreme temperatures.  

The analysis of count data usually reveals what is termed overdispersion. Overdispersion means that the observed variance of the count data significantly exceeds its observed mean. However, a Poisson-distributed variable has a variance equal to the mean and, thus, overdispersion could have severe consequences in the estimation of GLMs, and it needs to be accounted for \cite{fox2008}. To solve this issue, a dispersion parameter is introduced into the Poisson model so that $V[Y_t|\boldsymbol{X}_t] = \phi \mu_t$ where $\phi > 1$. This formulation implies that the conditional variance of $Y_t$ increases at a higher rate than its mean, which poses another problem, as there are no distributions belonging to {EDM} that display this property. Hence, under the condition of overdispersion, there is no probability density function for $Y_t$ and, therefore, the maximum likelihood method cannot be used to estimate the model's coefficients. Nonetheless, as stated by \citet{fox2008}, ``\textit{the maximum-likelihood estimation of a GLM yields the so-called quasi-likelihood estimators of the regression coefficients, which share many of the properties of maximum-likelihood estimators}''.

There are various measures that can be used to quantify the health burden of certain exposures in order to convey them successfully to the public \cite{Steenland2006}. Most studies quantify temperature-mortality associations in terms of Relative Risk (RR). In a Poisson regression, the estimated parameters of the regression $\beta_x$ can be used to calculate {RR} \cite{Barnett2010},
\begin{gather}
\begin{split}
    RR = \exp(\beta_x)
\end{split}
\end{gather}
where $\beta_x$ is a Poisson regression term related to exposure $x$, meaning that every unit increase in the associated exposure $x$ multiplies the expected rate of the outcome by $RR$. 

Another way to measure {RR} using counts is to estimate the number of expected deaths due to exposure to extreme temperatures and compare them to the number of expected deaths when there is no exposure to extreme temperatures. Let $A_1$ be the number of expected deaths given an exposure to extreme temperatures and $A_0$ the number of expected deaths given no exposure to extreme temperatures, the estimate for RR, $\widehat{RR}$ is given by \cite{Steenland2006}
\begin{align}\label{eq:15}
\begin{split}
\widehat{RR} = \frac{A_1}{A_0}.
\end{split}
\end{align}

This {RR} can be interpreted as the ratio between the risk of death given an exposure to extreme temperatures and the risk of death given no exposure to extreme temperatures. Another way to look at the {RR} value is to consider $RR - 1$ that gives the excess relative risk of deaths due to exposure to extreme temperatures and will be zero if there is no expected effect.

\subsection{Distributed Lag Models}

Temperature-mortality associations are characterised by their non-linear nature and delayed effects of an exposure. The Distributed Lag Models (DLM) were introduced in air pollution studies and aimed at detecting the delayed effect of an exposure on the response, albeit for linear associations. 

In the case of the air pollution investigation performed by \citet{Schwartz2000}, the authors intended to evaluate the effects of exposure to PM10 concentration lagged in time. To achieve this, the authors defined the following linear model,
\begin{align}
\begin{split}
Y_t  = \alpha + \beta_0 X_{t} + \beta_1 X_{t-1} + \dots + \beta_q X_{t-q} + \epsilon_t
\end{split}
\end{align}
where $X_{t-l}$ is the {PM10} measurement $l$ days before, $l = 0,1,\dots,q$, $Y_t$ is the death count registered at time $t$ and $\epsilon_t$ a random error. The regression coefficients $\beta_0, \beta_1, \dots, \beta_{q}$ reflect the effects of {PM10} concentration registered on days $t, t - 1, \dots, t - q$ on deaths registered on day $t$, respectively. 

The defined {DLM} is
\begin{align}
    f(\mathbf{X}_{t - \Delta t} \mid \boldsymbol{\beta}) = \sum_{l = 0}^{q} \beta_l X_{t - l} 
\end{align}
where $\Delta t \geq 0$ and $l = 0,1, \dots, q $ are the lag days considered.

In the case of temperature-mortality investigations, \citet{Armstrong2006} formulated the following quasi-Poisson regression
\begin{align}\label{eq:Armstrong}
\begin{split}
 E[Y_t] = \exp & \left\{ \alpha + f\left(\text{temp}_{t}\mid \boldsymbol{\beta}\right) + \texttt{seasonality control} + \texttt{covariates} \right\}
  \end{split}
\end{align}
where $Y_t$ is the death count for day $t$, $\text{temp}_{t}$ is temperature (in their case, mean temperature) registered for day $t$, $\boldsymbol{\beta}$ are the regression coefficients related to the temperature terms, $f(\cdot)$ is a function that links the response with the exposure, \texttt{seasonality control} represents a function or a set of variables to capture seasonality patterns and long-term trends of the outcome variable and \texttt{covariates} represent any other variables that can influence the response. The author applied a {DLM} to a linear-threshold model to capture the delayed effects of temperature on deaths. The linear-threshold model is defined by
\begin{align}\label{eq:4.2}
    f\left(\text{temp}_{t}\mid \boldsymbol{\beta}\right) = \beta_{C}~T_{C,t} + \beta_{H}~T_{H,t}
\end{align}
where $T_{C,t} = \max\left\{(\tau_C - \text{temp}_t),0\right\} ~ \mbox{and} ~ T_{H,t} = \max\left\{(\text{temp}_t - \tau_H),0 \right\}$ represent the excess of temperature below a defined cold-effect threshold $\tau_C$ and the excess of temperature above a defined hot-effect threshold $\tau_H$, respectively, and, the coefficients $\beta_{C}$ and $\beta_{H}$ are their respective regression coefficients. The application of the {DLM} on the linear-threshold model resulted in the functional form of $f\left(\text{temp}_{t}\mid \boldsymbol{\beta}\right)$ changing to
\begin{align}\label{eq:4.3}
    f\left(\text{temp}_{t - \Delta t}\mid \boldsymbol{\beta}\right) = \sum_{l=0}^{L} \beta_{C,l}~T_{C,t - l} + \sum_{l=0}^{L} \beta_{H,l}~T_{H,t - l}
\end{align}
where $T_{C,t}$ and $T_{H,t}$ have the same definition as before, while the $\beta_{C,l}$ and $\beta_{H,l}$ coefficients now represent the effects of cold and heat lagged by $l, l = 0,1,\dots,L$ days, respectively, where $L$ is the maximum number of lag days and $\Delta t \geq 0$. In this particular case, this {DLM} is considered an unconstrained model, as the coefficients are independently estimated from each other.

The $\beta_{C,l}$ and $\beta_{H,l}$ have simple interpretations \cite{Armstrong2006,Gasparrini2014}. From a forward perspective, an increase above the heat threshold on day $t$ will impact mortality risk on each of the days $t + l$. On the other hand, a decrease below the cold threshold on day $t$ will impact mortality risk on each of the days $t + l$, where $l = 0,1,\dots,L$. The terms $\beta_{H,l}$ or $\beta_{C,l}$ are the contributions from the exposure at time $t$ to the risk at times $t+0,\dots,t+L$.

\subsection{Proposed Models}\label{cha4:sec:models}

In this section, the temperature-mortality models developed for this work will be presented. The challenges of the temperature-mortality associations identified above, namely the non-linearity of the relationship and the delayed effects of the exposure on the response, will be addressed using the approaches presented in the previous subsections. An attempt to also estimate temperature-morbidity associations will be made. One of the main goals of this work is to develop a risk indicator with the highest spatial resolution possible for Mainland Portugal, in an attempt to issue risk warnings related to disaggregated areas of territory, taking into account the effects of temperature on the number of deaths and hospitalisations. The risk indicator will be based on the {RR} that can be computed from the estimates provided by GLMs. The models will estimate the temperature-mortality and temperature-morbidity associations related to each of the adequate areas of territory chosen. 

As it was mentioned before, Poisson time series regressions are the go-to models when the response variable is count data, like death and hospitalisation counts. Most of the times these kinds of data suffer from overdispersion, something that needs to be accounted for when estimating the regression parameters. Thus, the response variables will be considered to have a quasi-Poisson distribution, turning the regression into a quasi-Poisson regression. The usual model formulation employed in the literature \cite{Armstrong2006} takes the following form, presented in equation \ref{eq:4.1}:
\begin{gather}\label{eq:4.1}
\begin{split}
     E[Y_t] = \exp & \left\{ \alpha + f\left(\text{temp}_{t - \Delta t}\mid \boldsymbol{\beta}\right) + \texttt{seasonality control} + \texttt{covariates} \right\}
\end{split}
\end{gather}
where $Y_t$ is the death/hospitalisation count for day $t$, $f\left(\text{temp}_{t - \Delta t}\mid \boldsymbol{\beta}\right)$ is the functional form of the temperature terms registered on day $t - \Delta t$ with $\Delta t \geq 0$, allowing for delayed effect of temperature, $\boldsymbol{\beta}$ are the regression coefficients related to the temperature terms, \texttt{seasonality control} represents a function or a set of variables to capture seasonality patterns and long-term trends of the outcome variable and \texttt{covariates} represent any other variables that can influence the response. Additionally, $Y_t$ follows a quasi-Poisson distribution with $E[Y_t] = \mu$ and $V[Y_t] = \phi~\mu,~\phi>1$.

In this work, Model 1 will be based on a simpler and more direct {DLM} framework. The objective is to analyse and evaluate the performance of the framework on its predictive ability and risk warning accuracy.

\begin{figure}[h]
\centering
\begin{tikzpicture}
\node (v0) at (6,1) {M};
\node (v1) at (3,4) {I};
\node (v2) at (0,1) {T};
\node (v3) at (0,4) {$t$};
\draw [->] (v1) edge (v0);
\draw [->] (v2) edge (v0);
\draw [->] (v2) edge (v1);
\draw [->] (v3) edge (v1);
\draw [->] (v3) edge (v2);
\end{tikzpicture}
\caption{{DAG} for the structure of the relationships between time ($t$), temperature (T), influenza incidence (I) and mortality/morbidity (M) considered in the proposed models.}
\label{cha4:DAG}
\end{figure}
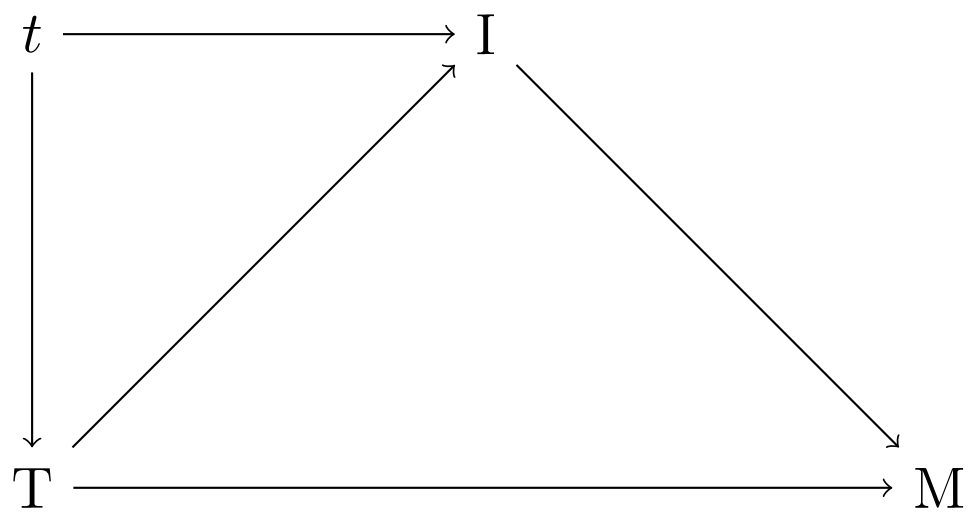

Given the several formulations for temperature-mortality associations, the models will include a function of time to capture seasonality and long term trends, temperature terms and influenza incidence. Yearly resident population data will be used as an offset to account for population variations over time. The following Directed Acyclic Graph (DAG), displayed in Figure \ref{cha4:DAG}, intends to represent the structure of the relationships assumed between the available variables considered important to the modelling of the temperature-mortality and temperature-morbidity associations. The relationships between time ($t$), ambient temperature (T), influenza incidence (I) and mortality/morbidity (M) are represented.

It is assumed that time ($t$) influences temperature and influenza incidence, as both variables show seasonal patterns, hence the arrows directed from $t$ to T and I. Furthermore, the direction of the arrow between T and I implies that a variation in ambient temperature has an effect on influenza incidence. Temperature was shown to have a negative correlation with influenza incidence \cite{Park2020}, i.e., lower temperatures are correlated with higher influenza incidence. As mentioned before, temperature exposure and influenza incidence have both harmful impacts on mortality and morbidity, hence the arrows directed at M from I and T \cite{Armstrong2006,Laaidi2013}.

It is important to include influenza incidence in these types of models, as influenza epidemics are associated with excess mortality due to respiratory complications that may occur \cite{Fowler2015}. Its seasonality is also a crucial aspect to take into consideration due to the peaks in influenza incidence during the winter time. The non inclusion of influenza incidence in the model would result in a biased estimation of the effects of lower temperatures, given that both register a similar yearly seasonality. On the other hand, the inclusion of an influenza incidence variable in the models will impute part of the deaths to observed influenza peaks, hopefully improving the predictive performance of the models and making the estimated effects of colder temperatures more precise and closer to the reality. However, it is important to note that influenza incidence is not a confounding factor for the temperature-mortality/morbidity association. It would only be a confounding factor in such associations if influenza incidence had both an effect on mortality/morbidity and, simultaneously, an effect on temperature, which is not a very plausible assumption. Rather, the assumption that temperature has an effect on influenza incidence is far more plausible \cite{Park2020}. For that reason, influenza incidence does not confound the effects of temperature on mortality/morbidity. However, temperature and influenza incidence have an interaction effect, as both exposures have an effect on the outcome, mortality/morbidity \cite{Corraini2017}. The joint effect of both exposures is expected to be higher than the effect expected by the sum of their individual effects.

The model will have the following form
\begin{gather}\label{eq:model_strc}
\begin{split}
      E[Y_t] = \exp \Big\{ \alpha & + \texttt{seasonality control} + f(\text{temp}_{t - \Delta t}|\boldsymbol{\beta}) \\ & + \texttt{influenza incidence} + \texttt{offset}\left[\log(\text{pop}_t)\right] \Big\} 
\end{split}
\end{gather}
where $Y_t$ is the death/hospitalisation count for day $t$, $\alpha$ is the intercept coefficient, $\Delta t = 0,1,\dots$ is a time lag, $\text{temp}_{t - \Delta t}$ represents temperature variables registered on day $t - \Delta t$, $\boldsymbol{\beta}$ are the regression coefficients related to the temperature terms, \texttt{seasonality control} represents a set of variables to capture seasonality patterns and long-term trends of the outcome variable and \texttt{influenza incidence} represents a set of variables to control for the effects of influenza in the response variable. 

Regarding the seasonality control, most studies control for day of the week. This is to avoid systematic errors that could underlie count data. For instance, death registrations could be more prevalent on work days when compared to the weekend days due to administrative issues, while hospitalisations could be more frequent on the weekend when people are free to seek medical services. Day of the week will be included in the model as a categorical variable defined by
\begin{gather}
\begin{split}
\sum_{d=1}^7 \delta_d \texttt{dow}_d(t) \quad \text{where}~~
   \texttt{dow}_d (t) = \begin{cases} 1 & \text{if day $t$  is weekday $d$} \\
    0 & \text{otherwise} 
    \end{cases},
\end{split}
\end{gather}
where $\delta_d$ is the coefficient related to the day of the week $d$ and $d = 1,2,3,4,5,6,7$ which correspond, respectively, to Sunday, Monday, Tuesday, Wednesday, Thursday, Friday and Saturday. As the model includes an intercept, one day of the week acts as the reference category, with its $\delta_d$ set to zero. 

Additionally, most studies also control for seasonality and trends with the use of spline functions of time. Spline functions are more complex when compared to other approaches like Fourier terms or Serfling Models and result in an increased number of variables in the model. Moreover, spline functions are interpolation methods used in a retrospective fashion in time series studies, not allowing for the prediction of the effects of time on mortality in the short-term outside the study period. In this work, the objective is to predict, in the short-term, mortality and morbidity counts and assess the risk in the following days using forecasted temperatures. Spline functions do not enable this. Hence, a Serfling Model \cite{Serfling1963} was employed. The polynomial terms allow for the capture of long term trends and the Fourier pair allows for the capture of yearly seasonality in mortality and morbidity. This model makes it possible to establish a mortality and morbidity baseline that will be the reference point from which to measure risk. Thus, seasonality was controlled for in the model by a categorical variable of day of the week and a Serfling Model defined as
\begin{gather}
\begin{split}
    \texttt{seasonality control} := & ~\alpha_1 \times t + \alpha_2 \times t^2 + \\ & + \alpha_3 \times \cos\left( \frac{2\pi ~}{365.25}t\right) + \alpha_4 \times \sin\left( \frac{2\pi }{365.25}t \right) + \sum_{d=1}^7 \delta_d \texttt{dow}_d(t) 
\end{split}
\end{gather}
where $\delta_d$ is the coefficient related to the day of the week $d$, $\alpha_1$ and $\alpha_2$ the coefficients related to the polynomial trend and $\alpha_3$ and $\alpha_4$ the coefficients related to the Fourier pair.

As mentioned before, the national weekly incidence of ILI per $100\,000$ residents was transformed into a national daily indicator with the use of a simple linear interpolation. By doing this, there are no jumps in the influenza incidence between days and there is a smoother evolution of influenza incidence values through time. In order to include influenza incidence in the models, the hypothesis that the national incidence values would be representative of the district and municipality incidence had to be considered true. Influenza incidence has a delayed effect on health \cite{Armstrong2006, Alberdi1998}, and similarly to other studies this was accounted for in the models presented here. A linear relationship between mortality/morbidity and influenza incidence is assumed with delayed effects accounted for with distributed lags. The following equation shows how influenza incidence was added to the model
\begin{gather}
\texttt{influenza incidence} := \sum_{l = 0}^{L_{ILI}} \gamma_{l} \texttt{ILI}_{t-l}
\end{gather}
where $L_{ILI}$ is the maximum number of lag days considered for influenza incidence, $\texttt{ILI}_{t-l}$ is the daily estimated influenza incidence on day $t-l$ and $\gamma_{l}$ the respective coefficient for lag $l$. 

All the models will be area specific, meaning that each area of territory chosen will have its own model and all of the data used to estimate these models will pertain to each of the areas. 

In the following subsections, the underlying rationale for the definition of the functional form of the temperature terms will be presented, along with the complete model definition.

\subsubsection{Model 1} \label{subsec:Model_1}

Model 1 is based on the {DLM} framework to account for the delayed effects of temperature. In formulating this model, the objective was to obtain a model that is simple to understand and interpret. Given that the intention was to use the estimates provided by this model to assist in the issuing of warnings to the population in the event of extreme temperature, a conservative perspective was needed and, thus, the focus turned to the most extreme exposures to which the population could be exposed, these being the minimum and maximum temperatures. Thus, for both minimum and maximum temperatures, temperature thresholds will be defined for which below or above, respectively, there is an expected effect of temperature on mortality/morbidity. The temperature thresholds will correspond to quantiles in the distribution of the minimum and maximum temperatures. In the case of cold during the winter, one wants to quantify by how many degrees the minimum temperature observed on day $t$ is below the threshold for cold. On the other hand, in the case of heat, during the summer, one wants to quantify by how many degrees the maximum temperature on day $t$ is above the threshold for heat. These temperature differentials will be the base of the {DLM} framework to estimate the effects of temperatures on mortality/morbidity. Additionally, the number of lag days to be considered needs to be defined for both cold and hot days. Many investigations report a different lag structure for low and high temperatures. Thus, different lag days will be considered for the minimum and maximum temperature differentials. Cold is known to have a longer effect on mortality/morbidity risk while heat has a more immediate effect. Thus, a higher lag will be needed for cold when compared to heat. 

Having explained the rationale behind the formulation of Model 1, the functional form of the temperature terms is the following
\begin{align}
\begin{split}
       f(\text{temp}_{t - \Delta t}|\boldsymbol{\beta}) = \sum_{l = 0}^{L_C} \beta_{C,l}~T_{C,t-l} + \sum_{l = 0}^{L_H} \beta_{H,l}~T_{H,t-l}
\end{split}
\end{align}
where $L_C = 0,1,\dots$ is the maximum number of lag days considered for cold, $L_H = 0,1,\dots$ is the maximum number of lag days considered for heat, $\beta_{C,l}$ are the regression coefficients for the effect of cold lagged $l = 0, \dots, L_C$ days, $\beta_{H,l}$ are the regression coefficients for the effect of heat lagged $l = 0, \dots, L_H$ days. The temperature differentials for cold and heat, $T_{C,t}$ and $T_{H,t}$, respectively, are measured as follows
\begin{gather}
\begin{split}
T_{C,t} = \max\left\{(\tau_C - \text{temp}^{min}_t),0\right\} \times \mathcal{I}_{C}(t),\\
T_{H,t} = \max\left\{(\text{temp}^{max}_t - \tau_H),0 \right\} \times \mathcal{I}_{H}(t),
\end{split}
\end{gather}
where $\tau_C$ is the minimum temperature ($\text{temp}^{min}$) value that occurs with a relative frequency $p_C$ considering the minimum temperature distribution during the cold semester, i.e. $\tau_C$ is the cold threshold in a specific area, $\tau_H$ is the maximum temperature ($\text{temp}^{max}$) value that occurs with a relative frequency $p_H$ considering the maximum temperature distribution during the warm semester, i.e. $\tau_H$ is the heat threshold, in a specific area. Additionally, $\text{temp}^{min}_t$ and $\text{temp}^{max}_t$ refer to the minimum and maximum temperatures observed on day $t$. In an effort not to have a heat differential during the winter and vice-versa, the temperature differentials for cold and heat are restricted to their specific semesters, thus, they are allowed to be different from zero from November to April (cold semester) for the cold differential and from May to October (warm semester) for the heat differential. This is achieved with the use of the indicator functions, $\mathcal{I}_{C}(t)$ and $\mathcal{I}_{H}(t)$, defined as follows
\begin{gather}
\begin{split}
    \mathcal{I}_{C}(t) = \begin{cases}  1 & \text{if day $t$ belongs to the cold semester} \\ 0 & \text{otherwise} \end{cases} \\
    \mathcal{I}_{H}(t) = \begin{cases}  1 & \text{if day $t$ belongs to the warm semester} \\ 0 & \text{otherwise} \end{cases}.
\end{split}
\end{gather}

In other words, $T_{C,t}$ and $T_{H,t}$ measure the excess of cold during the cold semester and the excess of heat during the warm semester based on defined cold and heat thresholds, respectively.

One can also experiment with constraints in the {DLM}. Given the advantages that constrained models provide, the following coefficient constraints will be considered 
\begin{align}
\begin{split}
\beta_{C,4} = \beta_{C,5}, ~\beta_{C,6} = \beta_{C,7},~ \beta_{C,8} = \dots =\beta_{C,11}, ~\beta_{C,12} = \dots = \beta_{C,L_C},\\ 
\beta_{H,4} = \beta_{H,5}, ~\beta_{H,6} = \beta_{H,7}
\end{split}
\end{align}

The structure of $f(\text{temp}_{t - \Delta t}|\boldsymbol{\beta})$ will allow the estimation of the overall cumulative risk and the analysis of the lag structure of the effects of low and high temperatures and the estimation of the number of deaths or hospitalisations per day, given a set of temperature observations.

Each parameter ($\tau_C,~\tau_H,~L_C,~L_H,~L_{ILI}$) used in this model will be specific to each area of territory. The values of the parameters will be chosen as the set that optimises a given fit criterion. The procedure for this sensitivity analysis to the parameter values chosen will be explained in Section \ref{sec:spec_choice}. 

In the case of Model 1, the number of expected deaths given no exposure to extreme temperatures $A_0$ for a given day $t$, mentioned in Section \ref{sec:GLM}, will be given by the model by replacing the values of the temperature differentials for cold and heat, $T_{C,t}$ and $T_{H,t}$, by 0 and the daily influenza incidence values by 0 as well. This yields a model estimate without any exposure to extreme temperatures and provides a baseline daily time series for mortality.

\subsubsection{Model Specification Choice}\label{sec:spec_choice}

This section details the model choices that are going to be considered and evaluated, so as to reach the model with the best fit for each area of territory. A grid search approach will be considered. 

Regarding Model 1, for each area of territory, the following listing presents the parameters for which a value needs to be chosen and the values indeed considered for each one, 
\begin{itemize}
    \item $L_C$ maximum number of lag days for cold, $L_C \in \{8, 10, 12 ,14\}$ , 
    \item $L_H$ maximum number of lag days for heat, $L_H \in \{4 ,5, 6, 7\}$ ,
    \item $L_{ILI}$ the maximum number of lag days for influenza incidence rate, $L_{ILI} \in \{8, 10,\\ 12 ,14\} $
    \item $\tau_C$ the cold threshold, with a relative frequency $p_C$ considering the minimum temperature distribution during the cold semester, $p_C \in \{0.40,0.35,0.30, 0.25, 0.20,\\ 0.15, 0.10, 0.05, 0.01\}$,
    \item $\tau_H$ the heat threshold, with a relative frequency $p_H$ considering the maximum temperature distribution during the warm semester, $p_H \in \{0.60,0.65,0.70, 0.75, 0.80,\\ 0.85, 0.90, 0.95, 0.99\}$.
\end{itemize}

A grid search will be used to extensively evaluate each combination possible for each area of territory and its goodness-of-fit. According to other research \cite{Armstrong2006}, the quasi-Akaike Information Criterion (QAIC), suited to overdispersed models, will be the fit criterion used.

\section{Results}

Some of the results and plots presented in this section rely on the \texttt{R} software package \textit{dlnm} \cite{Gasparrini2011}, developed by \citeauthor{Gasparrini2011}.

\vspace{0.1cm}

The models estimated refer only to temperature-mortality associations and were estimated only for data pertaining to the years between 1995 and 2019. Moreover, the areas of territory chosen for model estimation were the 18 districts of Mainland Portugal. A disaggregation of data to the municipality level would entail very few daily counts per municipality, which would have consequences for the precision of the models \cite{Bhaskaran2013}. Thus, the decision was made to use district-aggregated death count data to estimate the models and, subsequently, to use the estimated district models with the municipality temperature data as inputs. This assumes that the effects of temperature on mortality estimated for a district generalise to each of its municipalities.

\begin{figure}[h]
  \centering
  \includegraphics[width=0.7\textwidth]{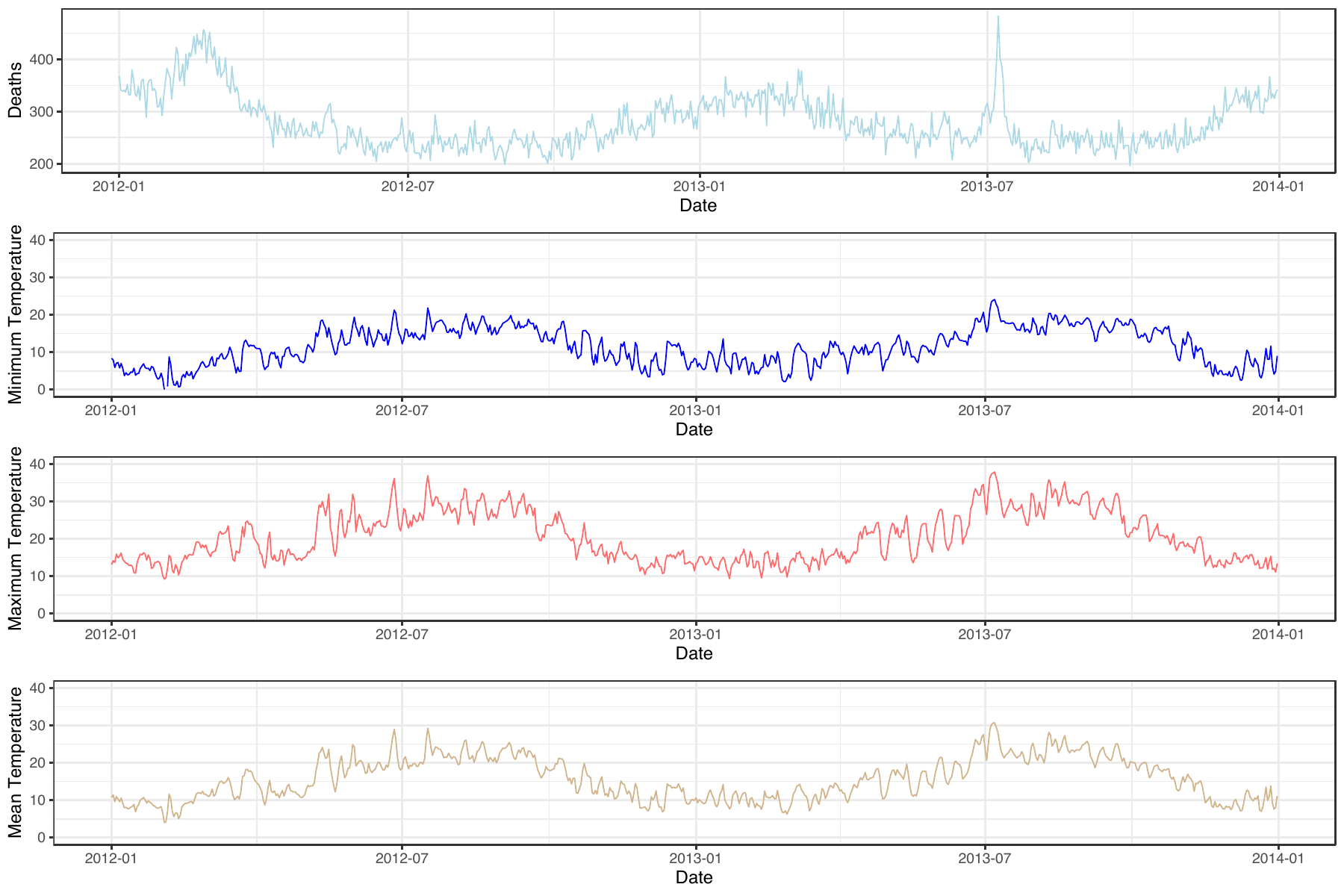}
  \caption{Time series of deaths and minimum, maximum and mean temperatures at a national level for the years 2012 and 2013.}
  \label{fig:Country.2012.2013}
\end{figure}

Figure \ref{fig:Country.2012.2013} displays daily time series for deaths and minimum, maximum and mean temperatures at a national level for the years 2012 and 2013. During this period, days 2012-02-23 and 2013-07-08 were the deadliest.

In this section, the specification choice results for Model 1 will be presented. Additionally, the results for the Lisboa District will be presented and used as examples of what could be presented for all of the other districts.

\subsection{Model 1}

The grid search for the assessment of the best set of parameter choices for the model was performed on a district basis. The {QAIC} was used to compare the models' goodness-of-fit given a set of parameter choices. Table \ref{tab:model.1.results} summarises the results for the parameter choices per District that resulted in the best quality models.

\begin{table}[ht]
\begin{center}
\footnotesize
\centering
\tbl{Results for the best parameter choices per District, for Model 1.}{
\begin{tabular}{lrrrrrrrr}
  \toprule
 District & $L_C$ & $L_H$ & $L_{ILI}$ & $p_C$ & $p_H$ & $\tau_C$ (\textdegree C) & $\tau_H$ (\textdegree C) & QAIC\\ 
  \midrule
  Aveiro & 14 & 4 & 8 & 0.40 & 0.85 & 8.67 & 28.48 & 52481.17 \\ 
  Beja & 14 & 4 & 8 & 0.40 & 0.60 & 8.19 & 30.73 & 43206.05 \\ 
  Braga & 14 & 6 & 8 & 0.40 & 0.85 & 7.04 & 29.08 & 52187.64 \\ 
  Bragança & 14 & 5 & 8 & 0.35 & 0.70 & 3.70 & 28.81 & 41293.55 \\ 
  Castelo Branco & 14 & 6 & 8 & 0.25 & 0.75 & 4.64 & 31.41 & 44853.25 \\ 
  Coimbra & 14 & 4 & 8 & 0.40 & 0.80 & 8.23 & 28.41 & 50463.01 \\ 
  Évora & 14 & 7 & 8 & 0.40 & 0.85 & 8.05 & 35.42 & 42286.90 \\ 
  Faro & 14 & 6 & 8 & 0.40 & 0.65 & 10.45 & 28.73 & 49586.64 \\ 
  Guarda & 14 & 7 & 8 & 0.40 & 0.85 & 4.94 & 31.25 & 43983.33 \\ 
  Leiria & 14 & 5 & 8 & 0.40 & 0.70 & 9.69 & 25.56 & 49929.82 \\ 
  Lisboa & 14 & 7 & 8 & 0.40 & 0.85 & 11.75 & 26.38 & 64797.67 \\ 
  Portalegre & 14 & 4 & 8 & 0.35 & 0.60 & 7.03 & 30.68 & 40896.99 \\ 
  Porto & 14 & 4 & 8 & 0.40 & 0.85 & 8.64 & 27.95 & 60857.06 \\ 
  Santarém & 14 & 7 & 8 & 0.40 & 0.85 & 8.48 & 32.89 & 51266.56 \\ 
  Setúbal & 14 & 5 & 8 & 0.40 & 0.85 & 10.56 & 29.94 & 54745.48 \\ 
  Viana do Castelo & 14 & 4 & 8 & 0.35 & 0.75 & 6.08 & 25.70 & 45062.07 \\ 
  Vila Real & 14 & 4 & 8 & 0.40 & 0.60 & 4.83 & 25.32 & 43834.12 \\ 
  Viseu & 14 & 6 & 8 & 0.40 & 0.85 & 5.43 & 29.91 & 49400.88 \\ 
   \bottomrule
\end{tabular}}
\label{tab:model.1.results}
\end{center}
\end{table}

First of all, it can be seen that the optimum value for $L_C$ is the same in all districts, with 14 days of lag for cold, the largest value considered in the grid search. The maximum number of lag days for the influenza incidence rate is also the same in all districts, with $L_{ILI} = 8$, the smallest value considered. Unlike $L_C$ and $L_{ILI}$, optimum values for $L_H$ differ between districts, with 4 days of lag being the most common (7 districts). Secondly, regarding the resulting optimum temperature thresholds, the probabilities associated with the cold threshold, $p_C$, are equal for most of the districts, settling at larger quantiles, suggesting that cold starts to have an effect on mortality at milder temperatures. On the other hand, the probabilities associated with the heat threshold, $p_H$, have a more diverse and extreme selection. In fact, with the cold thresholds the results showed that 14 out of the 18 districts have an optimum $p_C$ of $40\%$, associated with the milder quantile admissible in the grid search performed, with the remaining districts at $35\%$ (Bragança, Portalegre and Viana do Castelo) and $25\%$ (Castelo Branco), while the optimum $p_H$ ranges from $60\%$ to $85\%$ with 9 districts having the $85\%$ quantile as the optimum heat threshold, which is a more extreme position in the distribution of maximum temperatures. The placement of the optimum temperature quantiles suggests that the Portuguese population has a lower tolerance to cold temperatures.

\begin{figure}[ht]
  \centering
    \includegraphics[width=0.6\textwidth]{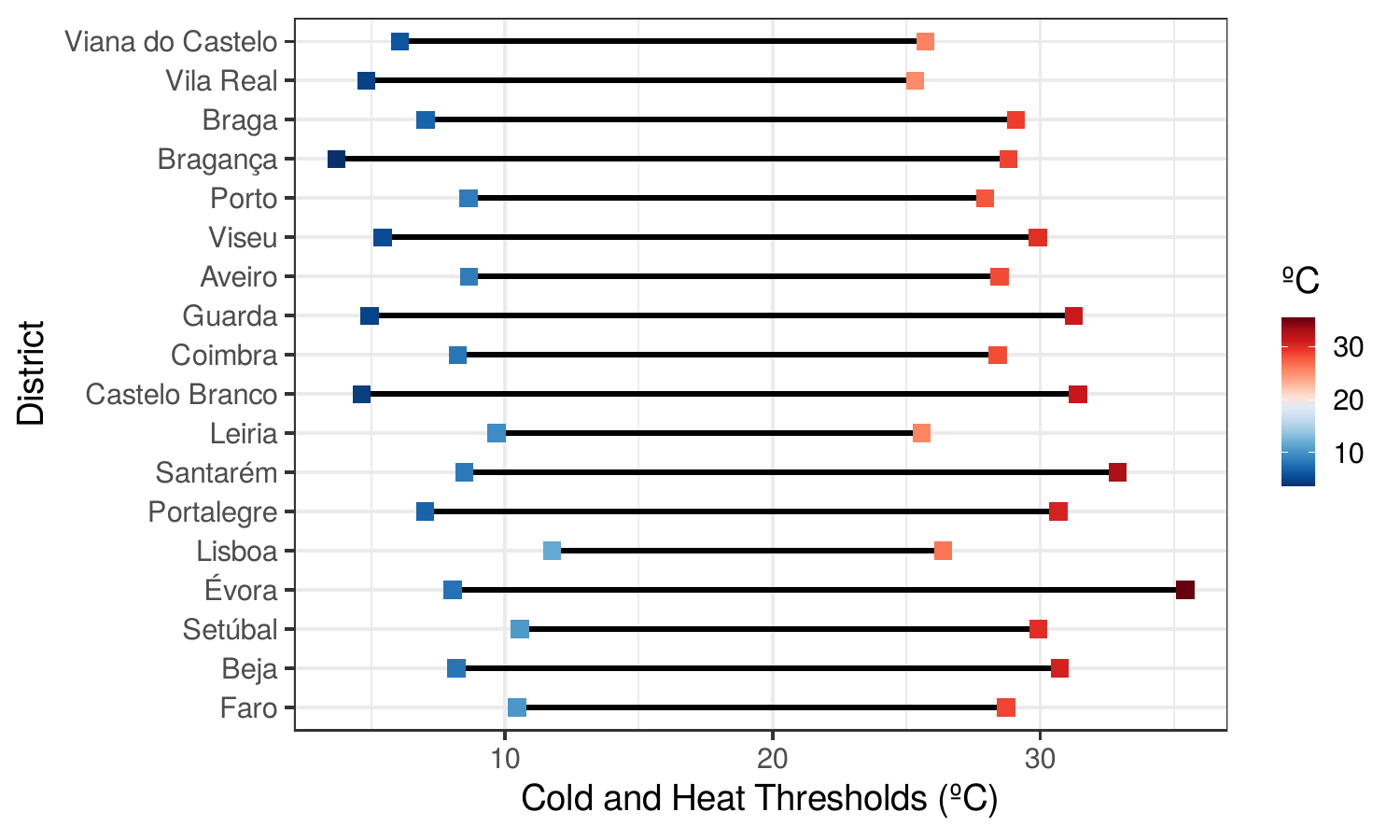}
  \caption{Graphical representation of the temperature thresholds, $\tau_C$ and $\tau_H$, organised by decreasing district centroid latitude, for Model 1.}
  \label{fig:Model_1_THD}
\end{figure}

Figure \ref{fig:Model_1_THD} shows a graphical representation of the temperature thresholds $\tau_C$ and $\tau_H$ organised by decreasing latitude, considering the district's geographical centroid. In this graphic, it is clear that some districts have a larger range between temperature thresholds, $\tau_H - \tau_C$. This could be seen as a measure of thermal comfort per district, as some populations could be considered more resilient than others. For the same temperature exposure, some populations have already exceeded their temperature thresholds while others have not.

Note that the temperature values differ between districts with the same $p_C$ or $p_H$ because each model is estimated using that district's own temperature data and, hence, its own temperature distribution.

Table \ref{tab:model.1.amp} shows some summary statistics for $\tau_C, \tau_H$ and $\tau_H - \tau_C$.
\begin{table}[h]
\centering
\footnotesize
\tbl{Summary statistics of $\tau_C$, $\tau_H$ and $\tau_H - \tau_C$.}{
\begin{tabular}{crrrrrrr}
\toprule
Variable & Min. & 1st Q. & Median & Mean & 3rd Q. & Max. & SD \\
\midrule  
$\tau_C$ & 3.70 & 5.59 & 8.12 & 7.58 & 8.66 & 11.75 & 2.29 \\
$\tau_H$ & 25.32 & 28.07 & 28.95 & 29.26 & 30.72 & 35.42 & 2.64 \\
$\tau_H - \tau_C$ & 14.63 & 19.44 & 21.27 & 21.68 & 24.46 & 27.37 & 3.67 \\
\bottomrule
\end{tabular}}
\label{tab:model.1.amp}
\end{table}

\begin{figure}[ht]
\centering
\subfloat[Cold thresholds.]{%
\label{fig:leftsubfig:THC.C}
\resizebox*{0.31\textwidth}{!}{\includegraphics{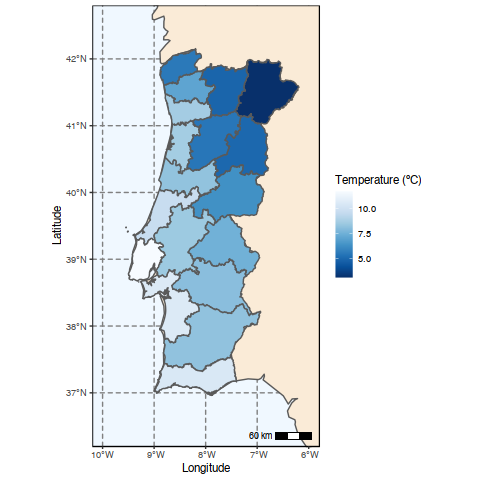}}}\hspace{5pt}
\subfloat[Heat thresholds.]{%
\label{fig:rightsubfig:THC.H}
\resizebox*{0.31\textwidth}{!}{\includegraphics{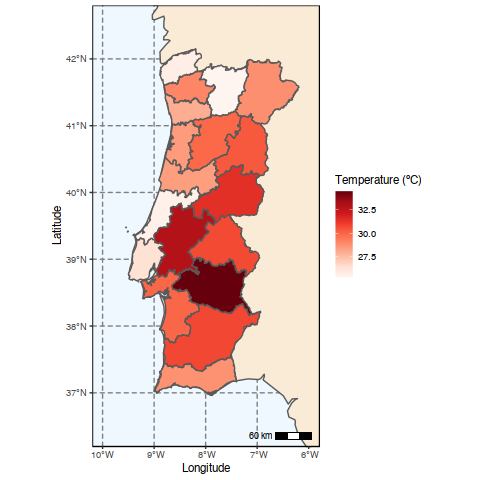}}}
\subfloat[Threshold range.]{%
\label{fig:rightsubfig:amp}
\resizebox*{0.31\textwidth}{!}{\includegraphics{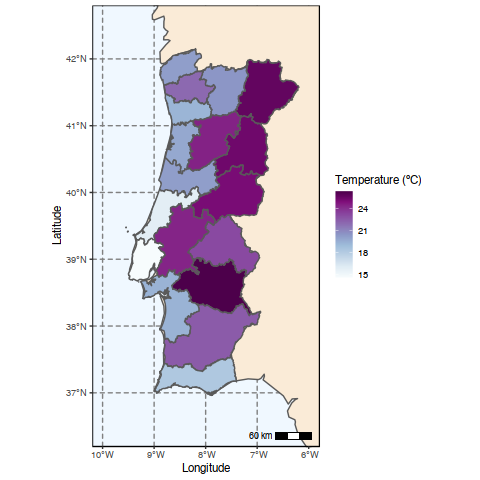}}}
\caption{Results for the best parameter choices for temperature thresholds per district.} \label{fig:Model.1.Thd}
\end{figure}

Figures \ref{fig:leftsubfig:THC.C} and \ref{fig:rightsubfig:THC.H} show the results for the cold and heat thresholds, $\tau_C$ and $\tau_H$, respectively, and Figure \ref{fig:rightsubfig:amp} shows the respective threshold range, $\tau_H - \tau_C$, represented on the map of Mainland Portugal.

A quick visual inspection of the maps suggests that the cold threshold values decrease as latitude increases, with lower thresholds being recorded in the northern part of the country, and also decrease towards the east, with lower thresholds being recorded in the more inland parts of the country (i.e. less negative longitudes). With regard to the heat thresholds, another pattern appears. Northern districts have lower heat thresholds whilst more inland regions seem to have higher heat thresholds. Moreover, threshold range could also be associated with longitude, as closeness to the sea provides milder climates.

To support the aforementioned associations, simple linear regressions to explain the variation of $\tau_C$ and $\tau_H$ by latitude and longitude, individually or jointly, were tested. The geographical location occupied by each district was summarised into the district's geographical centroids. Overall, the cold threshold $\tau_C$ revealed stronger associations with latitude and longitude than $\tau_H$. This could be due to the fact that $p_C$ is the same for most of the districts and the correlation with latitude and longitude could come only from the district's temperature distributions and its relation with latitude and longitude. Nevertheless, these are interesting associations. 

With regard to cold, populations seem to acclimatise to their specific temperature exposure distribution and not to a fixed minimum temperature threshold. The argument is not so strong when heat is concerned. In fact, $\tau_H$ and $p_H$ have a larger variation than their cold counterparts. Half of the districts share the same $p_H$ of $85\%$, suggesting some stabilisation on the same relative threshold, but the evidence is not as strong as in the case of cold. Additionally, the threshold range shows an association with longitude, with districts closer to the Western coastline being associated with a narrower threshold range.

Model estimates make it possible to calculate daily values for $\widehat{RR}$ per district to be of use as a risk measure. Table \ref{tab:model.1.RR} displays some summary statistics for the computed $\widehat{RR}$.

\begin{table}[h]
\centering
\tiny
\tbl{Summary statistics of daily $\widehat{RR}$ per district.}{
\begin{tabular}{lrrrrrrrrrr}
  \toprule
 District & Min. & 1st Q. & Median & Mean & 3rd Q. & 95\% Q. & 99\% Q. & 99.9\% Q. & Max. & SD \\ 
 \midrule
  Aveiro & 0.84 & 0.94 & 0.98 & 1.00 & 1.02 & 1.20 & 1.36 & 1.54 & 1.70 & 0.09 \\ 
  Beja & 0.86 & 0.94 & 0.97 & 1.00 & 1.03 & 1.19 & 1.32 & 1.51 & 1.67 & 0.09 \\ 
  Braga & 0.86 & 0.95 & 0.98 & 1.00 & 1.01 & 1.19 & 1.35 & 1.54 & 1.79 & 0.09 \\ 
  Bragança & 0.87 & 0.94 & 0.96 & 1.00 & 1.02 & 1.21 & 1.36 & 1.47 & 1.58 & 0.09 \\ 
  Castelo Branco & 0.86 & 0.94 & 0.96 & 1.00 & 1.03 & 1.22 & 1.39 & 1.62 & 1.77 & 0.10 \\ 
  Coimbra & 0.86 & 0.95 & 0.98 & 1.00 & 1.02 & 1.20 & 1.35 & 1.51 & 1.58 & 0.09 \\ 
  Évora & 0.88 & 0.95 & 0.97 & 1.00 & 1.02 & 1.19 & 1.36 & 1.53 & 1.78 & 0.09 \\ 
  Faro & 0.89 & 0.93 & 0.96 & 1.00 & 1.03 & 1.21 & 1.39 & 1.58 & 1.81 & 0.10 \\ 
  Guarda & 0.83 & 0.94 & 0.97 & 1.00 & 1.02 & 1.22 & 1.41 & 1.63 & 1.83 & 0.10 \\ 
  Leiria & 0.85 & 0.95 & 0.98 & 1.00 & 1.02 & 1.16 & 1.29 & 1.43 & 1.53 & 0.08 \\ 
  Lisboa & 0.87 & 0.95 & 0.98 & 1.00 & 1.01 & 1.17 & 1.33 & 1.51 & 1.81 & 0.08 \\ 
  Portalegre & 0.87 & 0.93 & 0.96 & 1.00 & 1.03 & 1.21 & 1.35 & 1.51 & 1.66 & 0.10 \\ 
  Porto & 0.88 & 0.95 & 0.98 & 1.00 & 1.01 & 1.18 & 1.31 & 1.49 & 1.71 & 0.08 \\ 
  Santarém & 0.87 & 0.95 & 0.97 & 1.00 & 1.01 & 1.20 & 1.39 & 1.62 & 1.93 & 0.09 \\ 
  Setúbal & 0.88 & 0.95 & 0.98 & 1.00 & 1.01 & 1.18 & 1.33 & 1.56 & 2.05 & 0.09 \\ 
  Viana do Castelo & 0.87 & 0.94 & 0.97 & 1.00 & 1.02 & 1.21 & 1.38 & 1.58 & 1.74 & 0.10 \\ 
  Vila Real & 0.85 & 0.94 & 0.97 & 1.00 & 1.03 & 1.19 & 1.31 & 1.49 & 1.59 & 0.09 \\ 
  Viseu & 0.87 & 0.94 & 0.97 & 1.00 & 1.02 & 1.21 & 1.40 & 1.80 & 2.03 & 0.10 \\ 
   \bottomrule
\end{tabular}}
\label{tab:model.1.RR}
\end{table}

Table \ref{tab:model_1_net_risk} summarises the cumulative {RR} over the lag period and exposure considered. The temperature values corresponding to the district's 1\% minimum temperature quantile and 99\% maximum temperature quantile and a 90\% Confidence Interval (CI) are also presented. Considering these temperatures for the cold and heat cases, heat presents a higher risk of mortality to the population when compared to cold. It is interesting to see that, in the case of Évora and Faro, an exposure of 40\textdegree C in Évora presents less of a risk than an exposure of 35\textdegree C in Faro, in terms of cumulative {RR}. This is clearly due to the higher temperatures that the Évora population is exposed to and their ability to adapt to these temperatures. A similar situation can be found for cold. Consider, for example, the Guarda and Lisboa districts. For a temperature exposure of $-1$\textdegree C, Guarda's population is subjected to less risk of mortality than the Lisboa population at an exposure of 7\textdegree C, a fairly different temperature exposure. This highlights the temperature variations and discrepancies in population {acclimatisation} within Mainland Portugal.

\begin{table}[h]
\tiny	
\centering
\tbl{Cumulative temperature effects per district and type of exposure, cold or heat.}{
\begin{tabular}{lccccccc}
  \toprule
  & \multicolumn{3}{c}{Cold} & & \multicolumn{3}{c}{Heat} \\
  \cmidrule{2-4}\cmidrule{6-8}
  District & $1\% ~\text{Q.}~\text{temp}^{min}$ (\textdegree C) & $RR$ & $90\%$ CI & & $99\%~ \text{Q.}~\text{temp}^{max}$ (\textdegree C) & $RR$ & $90\%$ CI \\ 
  \midrule
  Aveiro & 2.56 & 1.37 & 1.32 - 1.43 & & 33.45 & 1.41 & 1.36 - 1.46 \\ 
  Beja & 1.93 & 1.23 & 1.16 - 1.31 & & 39.08 & 1.39 & 1.32 - 1.46 \\ 
  Braga & 0.46 & 1.34 & 1.29 - 1.40 & & 33.72 & 1.41 & 1.36 - 1.47 \\ 
  Bragança & -1.54 & 1.33 & 1.24 - 1.43 & & 35.02 & 1.36 & 1.29 - 1.44 \\ 
  Castelo Branco & 0.16 & 1.27 & 1.20 - 1.34 & & 37.43 & 1.56 & 1.48 - 1.64 \\ 
  Coimbra & 1.81 & 1.34 & 1.27 - 1.40 & & 34.72 & 1.41 & 1.35 - 1.47 \\ 
  Évora & 1.99 & 1.37 & 1.28 - 1.48 & & 40.05 & 1.45 & 1.36 - 1.54 \\ 
  Faro & 5.00 & 1.28 & 1.22 - 1.34 & & 34.54 & 1.54 & 1.49 - 1.60 \\ 
  Guarda & -1.15 & 1.20 & 1.13 - 1.28 & & 35.42 & 1.51 & 1.43 - 1.59 \\ 
  Leiria & 3.69 & 1.29 & 1.23 - 1.35 & & 33.59 & 1.30 & 1.25 - 1.35 \\ 
  Lisboa & 6.66 & 1.35 & 1.31 - 1.38 & & 30.23 & 1.41 & 1.38 - 1.44 \\ 
  Portalegre & 1.45 & 1.24 & 1.14 - 1.33 & & 39.56 & 1.50 & 1.42 - 1.58 \\ 
  Porto & 2.82 & 1.35 & 1.31 - 1.39 & & 32.70 & 1.38 & 1.35 - 1.42 \\ 
  Santarém & 1.91 & 1.32 & 1.26 - 1.38 &  & 38.34 & 1.51 & 1.45 - 1.57 \\ 
  Setúbal & 5.03 & 1.37 & 1.32 - 1.42 & & 34.13 & 1.40 & 1.35 - 1.44 \\ 
  Viana do Castelo & 0.31 & 1.44 & 1.36 - 1.53 & & 31.94 & 1.45 & 1.38 - 1.52 \\ 
  Vila Real & -1.30 & 1.23 & 1.15 - 1.30 & & 33.00 & 1.33 & 1.27 - 1.39 \\ 
  Viseu & -0.79 & 1.33 & 1.27 - 1.40 & & 34.12 & 1.64 & 1.57 - 1.72 \\ 
   \bottomrule
\end{tabular}}
\label{tab:model_1_net_risk}
\end{table}

\subsection{Lisboa District}\label{sub.sec:Lisboa District}

The Lisboa district will be the use case for the several results that can be more comprehensively presented and performed for each one of the other districts. This specific district was chosen on the basis that it is the most populated district and provides larger daily mortality counts than the other districts, thus, providing more robust results. 

\begin{figure}[ht]
\centering
\subfloat[Model 1 - Minimum Temperatures.]{%
\label{fig:cum_ov:THC.C}
\resizebox*{0.45\textwidth}{!}{\includegraphics{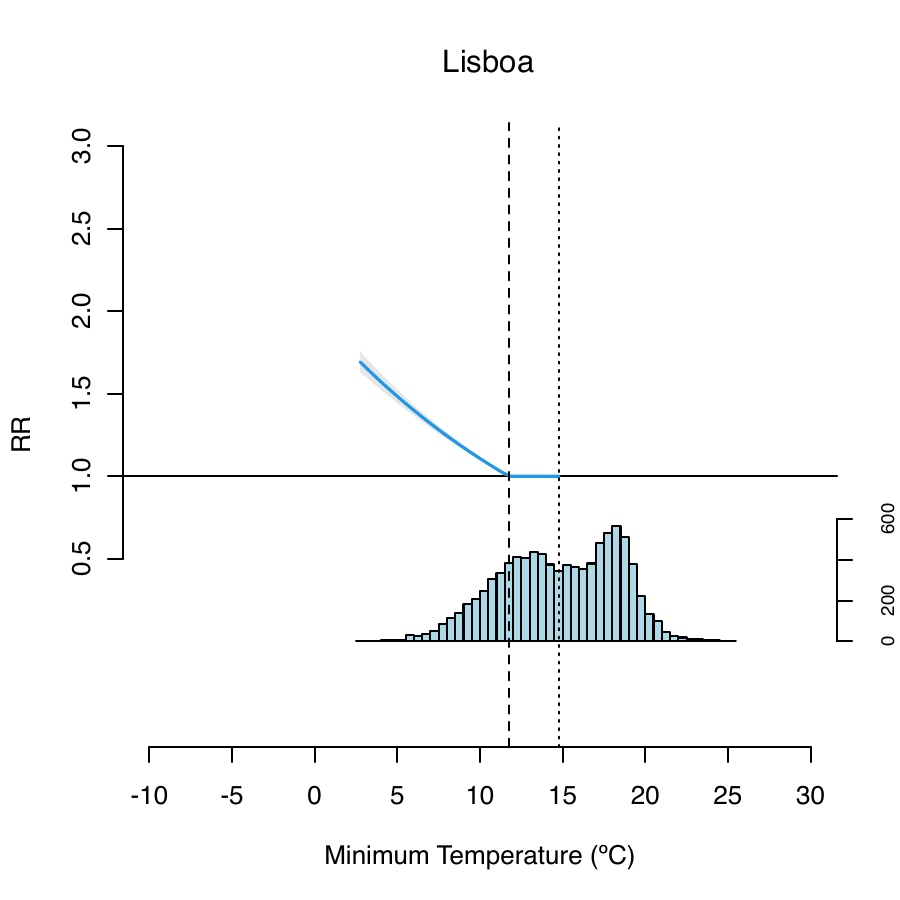}}}\hspace{5pt}
\subfloat[Model 1 - Maximum Temperatures.]{%
\label{fig:cum_ov:THC.H}
\resizebox*{0.45\textwidth}{!}{\includegraphics{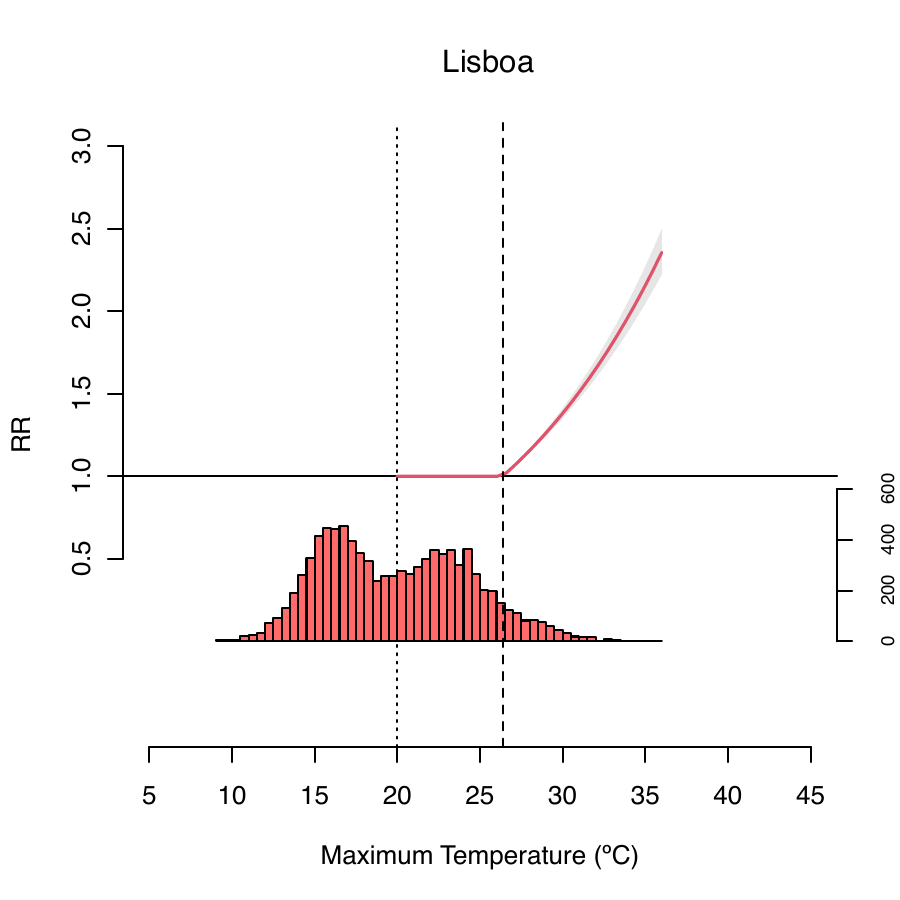}}}
\caption{Overall cumulative {RR} associated with minimum (left) and maximum (right) temperatures for Model 1 for the Lisboa district.}
\label{fig:Lisboa_OVER_RR}
\end{figure}

Figure \ref{fig:Lisboa_OVER_RR} combines the exposure-response curves for the Lisboa district provided by Model 1. The lines represent the estimated cumulative {RR} when only temperature exposure is concerned. Moreover, it is an overall cumulative {RR} because the risk is cumulated over the lag period considered. The dotted vertical lines represent the district's average minimum or maximum temperature during the study period and dashed lines represent the district's cold or heat thresholds, respectively. The grey shaded area around the coloured blue or red exposure--response lines represent their respective {RR} 90\% {CI}. For these risk-temperature associations, the computed {RR} has as its baseline the number of deaths when the respective population is exposed to the average minimum or maximum temperature of its district, accordingly. When minimum temperatures are concerned, exposures below the cold threshold are associated with an increase in {RR}. Meanwhile, when maximum temperatures are concerned, exposures above the heat threshold are associated with an increase in {RR}.

\begin{figure}[ht]
\centering
\subfloat[Model 1 - Cold Effect.]{%
\label{fig:Lisboa_Lag_Cold}
\resizebox*{0.45\textwidth}{!}{\includegraphics{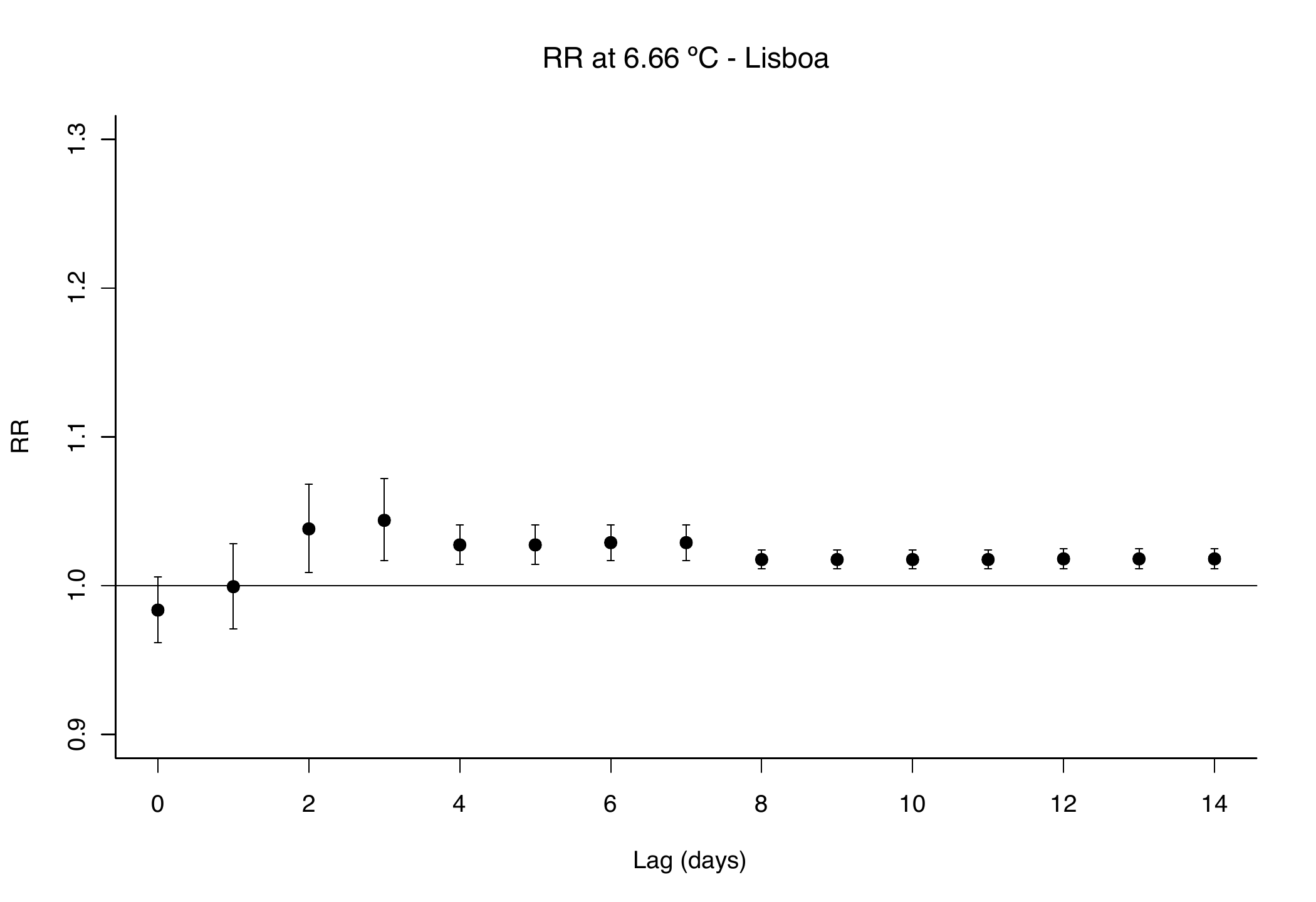}}}\hspace{5pt}
\subfloat[Model 1 - Heat Effect.]{%
\label{fig:Lisboa_Lag_Heat}
\resizebox*{0.45\textwidth}{!}{\includegraphics{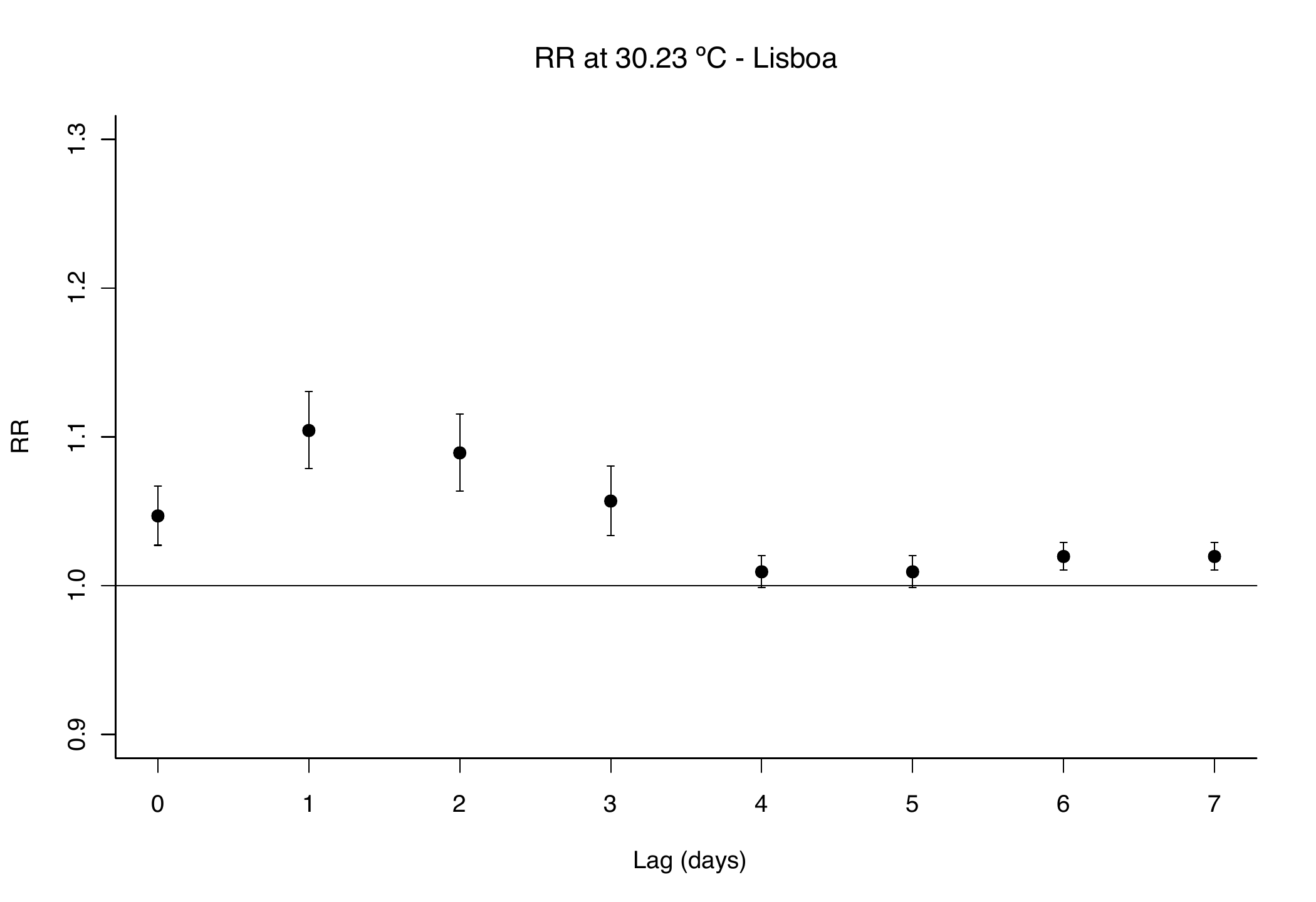}}}
\caption{Lagged effects, {RR}, considering an exposure equal to the district's 1\% minimum temperature quantile and an exposure equal to the district's 99\% maximum temperature quantile, with their respective 90\% CI.}
\label{fig:Lisboa_Lag}
\end{figure}

Besides the exposure-response curves, there are lag-response structures. Figures \ref{fig:Lisboa_Lag_Cold} and \ref{fig:Lisboa_Lag_Heat} combine the lag-response structures for the Lisboa district, considering an exposure to cold and heat, respectively.

In the case of cold, peak risk is reached at the third day after exposure, with a gradual decrease in risk in the following days. As expected per the literature, cold effects seem to linger over the lag period, without reaching a non-significant risk. At the same time, heat effects reach a peak risk at one day after exposure and are followed by a steeper decrease in risk over the next couple of days after the peak. From the fourth day onwards, heat effects are fairly negligible. The cold effects are, thus, characterised by a delayed peak risk and a more lasting effect while heat effects are more immediate and do not last nearly as long.

\section{Discussion}

One difficulty encountered was the small number of daily deaths at the municipality level, as several municipalities had null or very low death counts on several days. According to \citet{Bhaskaran2013}, an average of tens of events per day is needed for credible precision of the estimated models. This problem was solved by moving on to the next level of aggregation, the districts, consequently reducing the spatial resolution. Nevertheless, this trade-off was necessary to obtain reliable estimates. 

In this work, temperature-mortality associations were estimated for each one of the 18 districts in Mainland Portugal based on one model. The results of the model were presented and compared between districts. The models provide mortality estimates for the whole year and make it possible to establish an all-year-round mortality baseline which, subsequently, makes it possible to estimate a {RR} of mortality. As it was explained, the model not only accounts for the effects of temperature exposure but also for the effects of influenza incidence as illustrated in the {DAG} in Figure \ref{cha4:DAG}. The $\widehat{RR}$ values provided reflect this relationship and, given the similarity between the seasonality of low temperatures and of influenza incidence, early warning systems should also take this into account \cite{Park2020, Fowler2015}. 

Model 1 describes a simple and conservative approach to the challenge of estimating temperature-mortality associations. It is based on the {DLM} framework and receives as inputs time of the year, maximum and minimum temperature values and influenza incidence to provide a daily mortality estimate. The use of maximum and minimum temperature values means that the model takes into account the most extreme temperature exposures registered in the study period and provides a risk measure. As the effects of climate change increase the frequency of extreme temperature events \cite{Sanderson2017}, mean daily temperature may not provide the full picture of exposure. Thus, the use of maximum and minimum temperatures could provide a better framework for public health prevention and early warning systems in the very near future. This was the rationale behind the formulation of Model 1. Furthermore, the analysis of the optimum temperature thresholds has provided evidence of population {acclimatisation} to their district's climate \cite{DeFreitas2015}. Optimum cold and heat thresholds proved to differ between districts on both the absolute and the relative temperature scales, indicating that populations acclimatise to their own environment and perform behavioural adaptations. Were this not to happen, absolute temperature thresholds would be expected to be very similar across districts, which is clearly not the case given the results presented in this work. Evidence of population {acclimatisation} to their specific climates has been frequently presented in the literature \cite{DeFreitas2015,Guo2016,GASPARRINI2015369,Guo2014}. Additionally, it is also interesting to note that optimum cold thresholds are, in most cases, relatively mild temperatures when compared to optimum heat thresholds, which lie at the more extreme end of the maximum temperature distribution. This suggests that the effects of \textit{cold} temperatures on mortality start at fairly mild temperatures and grow stronger as temperatures decrease. This is corroborated by the findings of \citet{GASPARRINI2015369} which concluded that the effect of days of extreme temperature was substantially less than that attributable to milder but non-optimum weather with more temperature-attributable deaths caused by cold. Moreover, optimum cold thresholds showed a clear relationship with latitude and longitude, which is in line with what has been reported \cite{DeFreitas2015,GASPARRINI2015369}.

In terms of limitations, the use of a district temperature index results in a loss of information because municipality-specific temperatures are summarised by their weighted averages. The more spatially specific a temperature exposure is, the more representative it is. However, due to the aforementioned challenges of low mortality counts this was a necessary step. Secondly, different population sizes and population structures, like ageing populations, per district result in different mortality counts. Despite models being adjusted for population size, lower or higher mortality counts affect model precision.

\renewcommand{\doi}[1]{doi: \href{https://doi.org/#1}{\nolinkurl{#1}}}
\bibliographystyle{unsrtnat}
{\tiny
\bibliography{sample}}
\end{document}